# Relaxing the Equal-Weight Assumption: A Citation Intent-Framework for Novelty Measurement of Academic Papers

Yi Xiang, Chenggang Yang, Chengzhi Zhang[*]

Nanjing University of Science and Technology, 210094, Nanjing, China

**Abstract:** Quantifying academic papers’ novelty through the lens of recombinant innovation is a foundational paradigm in scientometrics. However, traditional approaches typically rely on an equal-weight assumption, treating knowledge units as equally important while overlooking their differentiated contributions to a paper's substantive novelty. To address this limitation, this study proposes a measurement framework that integrates fine-grained citation intents to capture these differences contribution. Leveraging deep learning models, we classify in-text citation contexts into three primary intent categories: Background, Method, and Result Comparison. These intents are then translated into ordinal weights and incorporated into the computation of combinatorial novelty. Empirical validation against external expert benchmark datasets shows that the intent-weighted measures improve the directional alignment with human expert judgments compared to unweighted baselines, while citation intent provides more informative differentiation than citation frequency alone. Extensive sensitivity and robustness analyses across alternative benchmark datasets, intent-weight specifications, and novelty measurement formulations further support the robustness of the main empirical patterns. Overall, this study demonstrates the value of relaxing the equal-weight assumption through citation-intent information in novelty measurement and illustrates how advanced scientific text-mining techniques can be integrated into large-scale research evaluation.

## 1. Introduction

Novelty serves as a pivotal metric for evaluating academic literature, quantifying the innovative leap and divergence of specific research relative to the existing knowledge corpus (Shibayama et al., 2025). However, most scientific research involves incremental advances rather than the breakthrough contributions that lead to paradigm shifts (Kuhn, 1997). This incremental nature is particularly relevant amid the rapid growth of global scholarly output, as the development of domain knowledge may not keep pace with the increasing volume of publications, leading to greater knowledge redundancy. Developing robust novelty measures is therefore important for improving research evaluation, identifying disruptive innovations, and supporting scientific progress.

Current approaches to novelty measurement generally fall into two broad paradigms. The first is the traditional scientometric approach rooted in the theory of recombinant innovation (Schumpeter, 1934). It assumes that innovation arises from the recombination of existing knowledge, and therefore measures novelty by identifying knowledge units and assessing the novelty of their combinations (Uzzi et al., 2013; Wang et al., 2017). The second is a more recent computational approach driven by advances in Natural Language Processing (NLP) and Large Language Models (LLMs). Studies following this approach typically measure novelty through semantic similarity between texts (Shibayama et al., 2021) or by leveraging prompt engineering and agent-based frameworks to assess paper novelty (Hou et al., 2026).

[*] Corresponding author, E-mail: zhangcz@njust.edu.cn

This study builds on the recombinant innovation paradigm. This approach captures the evolution of scientific knowledge and has been applied to large historical corpora, providing a clear theoretical basis and broad applicability across disciplines. In contrast, AI-based approaches may have weaker theoretical grounding and are often constrained by the limited availability of annotated datasets for evaluation, which can affect the robustness of their findings.

Within the recombinant innovation paradigm, cited journals are commonly used as proxies for the knowledge elements of a paper (Kedrick et al., 2025). Compared with finer-grained textual elements such as keywords or research entities (Liu et al., 2022), journals provide standardized representations that can be compared across disciplines. Their broad availability also makes them suitable for large-scale scientometric analyses. However, existing measures mainly focus on combinations of cited journals and rely on an equal-weight assumption, under which all cited references are treated as contributing equally to the focal paper’s knowledge construction. This assumption does not account for differences in the importance of individual knowledge units.

The equal-weight assumption also overlooks the complexity and heterogeneity of citation intents (Garfield, 1965). Although theoretical frameworks often view citations as evidence of knowledge exchange and intellectual influence, empirical studies show that citations may also arise from courtesy, institutional requirements (Ziman, 1969), or motives unrelated to knowledge transfer, such as increasing research visibility (MacRoberts & MacRoberts, 1989). For example, previous studies have found that academic papers often contain perfunctory citations that make limited substantive contributions, while references that form the foundation of a study represent only a small share of its bibliography (Moravcsik & Murugesan, 1975; Prabha, 1983). These findings suggest that citations differ in their contribution to a paper’s knowledge construction (Bonzi et al., 1982; Zhu et al., 2015). Ignoring this heterogeneity in citation-based novelty measures may therefore distort the knowledge composition represented by these measures and introduce systematic bias (Bornmann et al., 2019).

To address these limitations, this study extends the recombinant innovation approach to novelty measurement by incorporating citation intent. Using the biomedical domain as a testbed, we extract in-text citation contexts from the PubMed Central (PMC) dataset[1]. We then use a deep learning model to classify citation sentences into three categories: Background, Method, and Result Comparison. The resulting citation-intent information is used to relax the equal-weight assumption by differentiating the roles of cited knowledge units. These intent-based distinctions are represented as weights for knowledge units, with cited journals serving as proxies, and are incorporated into the calculation of pairwise and document-level novelty.

To examine the contribution of citation intent, we also incorporate the mention frequency of cited journals as a separate weighting strategy and baseline comparator. We validate the resulting novelty measures using the F1000 expert-evaluation dataset and conduct additional sensitivity and robustness analyses. The results show that citation intent provides complementary information for novelty measurement, whereas citation frequency alone provides limited additional information.

[1] https://pmc.ncbi.nlm.nih.gov/tools/openftlist/

This comparison suggests that distinguishing the semantic context of citations provides more informative differentiation of knowledge-unit importance than relying on citation frequency alone.

The primary contributions of this study are threefold:

First, this research relaxes the conventional equal-weight assumption in recombinant innovation by incorporating citation intent into the weighting of cited knowledge units. By distinguishing the roles that cited knowledge units play in the research process, we provide a feasible approach for extending combinatorial novelty measures beyond uniform weighting.

Second, by comparing citation-intent features with frequency-based benchmarks, this study provides empirical evidence that citation-related information does not contribute equally to novelty measurement. Citation intent offers more informative differentiation of knowledge-unit importance than citation frequency alone, highlighting the value of incorporating semantic citation-context information into scientometric indicators.

Finally, this study extends the application of citation intent classification to scientometric analysis. Previous research has focused primarily on developing and evaluating automated citation-intent classification methods, while their use in scientometric indicators remains relatively limited. By incorporating citation intent into the novelty measurement process, this study demonstrates how citation-context information can be used in downstream bibliometric analysis and provides a basis for applying citation-intent classification to other citation-based indicators.

# 2. Related work

This section reviews existing approaches to document-level novelty measurement and their limitations. It then examines citation intent research, from theoretical taxonomies to automated classification, and identifies the gaps that motivate the proposed framework.

## 2.1 Measurement of Academic Paper Novelty

Within scientometrics, a major approach to novelty measurement is rooted in Schumpeter’s (1934) theory of recombinant innovation, which Uzzi et al. (2013) subsequently operationalized into quantitative measures of literature novelty. This perspective assumes that scientific innovation arises from the recombination of existing knowledge. Accordingly, novelty measurement focuses on the atypicality of knowledge combinations, making the selection of appropriate knowledge units a central issue.

The most common approach uses cited references as proxies for knowledge, measuring document-level novelty through the combinatorial novelty of cited journals (Lee et al., 2015; Wang et al., 2017) or the semantic similarity among references (Shibayama et al., 2021). Its main advantages are the wide availability of citation data and applicability across disciplines. However, citation does not always indicate how external knowledge contributes to a paper’s actual innovation, given the diverse functions of citations. This creates limitations for citation-based measures of novelty (Bornmann et al., 2019; Fontana et al., 2020). With advances in NLP, some studies have instead extracted keywords (Yan et al., 2020; Luo et al., 2022; Arts et al., 2025), research entities (Liu et al., 2022; Yu & Romero, 2024), or domain-specific vocabularies (Mishra & Torvik, 2016; Ruan et al., 2025) from texts as knowledge units. These approaches provide a more direct representation of research content, but the structure of knowledge differs substantially across disciplines, making it difficult to define standardized text-based units with a common taxonomy.

This limits their applicability at a large scale. More recently, some studies have combined citation data with textual information to obtain more comprehensive measures of novelty (Shi & Evans, 2023; Wang et al., 2025).

Beyond recombination-based approaches, advances in NLP have also led to novelty measures based on textual semantic similarity. These studies derive semantic representations from titles and abstracts (Jeon et al., 2023; Yin et al., 2023; Peng et al., 2025; Yan et al., 2025) or from extracted contribution sentences (Wang et al., 2023). Because their underlying logic is similar to that of plagiarism detection (Alvi et al., 2021; Bohra et al., 2022), however, such measures may have difficulty distinguishing substantive knowledge increments from differences in writing style. More recently, LLMs have been applied to novelty measurement through zero-shot evaluation of abstracts (Lin et al., 2025; Tan et al., 2025) and evidence-extraction approaches designed to improve methodological reliability (Afzal et al., 2026; Zhang et al., 2026; Hou et al., 2026). These approaches also address concerns about the interpretability of LLM-based measures, particularly those related to hallucinations (Kalai et al., 2024; Lin et al., 2024).

Although AI for Science has expanded the methodological options for novelty measurement, measures based on recombinant innovation theory and cited journals as knowledge proxies remain widely used in large-scale empirical studies. They have been applied to examine the relationship between novelty and academic impact (Chai & Menon, 2019) and peer-review delays (Liang et al., 2025), as well as the effects of AI interventions (Bianchini et al., 2026) and societal shocks (Ni & Wang, 2025) on scientific output. Their continued use reflects the practical advantages of citation data for large-scale analysis and its comparability across disciplines.

## 2.2 Automated Citation Intent Classification

A prerequisite for automated citation intent classification is a standardized taxonomy that defines the semantic boundaries of different intent categories. The scientometrics community has conducted extensive theoretical work in this area. Early studies mainly used case-based analyses to identify the motivations underlying citation behavior, ranging from the 15 citation intents summarized by Garfield (1965), to the four dichotomous dimensions proposed by Moravcsik and Murugesan (1975), and later to the 12-category taxonomies developed by Spiegel (1977) and Teufel et al. (2006a). These frameworks captured a wide range of potential citation intents, but their large number of categories can result in semantic overlap in automated classification. Machine learning models may struggle to distinguish such fine-grained categories, while the manual annotation of training data also requires substantial effort and may lead to consistency issues (Zhang et al., 2025). Subsequent studies therefore focused on reducing and consolidating the dimensions of these frameworks (Abu-Jbara et al., 2013; Jha et al., 2017; Lin, 2018). For example, Cohan et al. (2019) developed a three-category framework for computer science and biomedical literature, comprising Background, Method, and Result Comparison. Although coarser than earlier taxonomies, these categories are more suitable for automated classification. Accordingly, this study adopts Cohan’s tripartite framework.

In terms of algorithmic evolution of this task, early studies mainly relied on traditional machine learning methods. Because these models did not directly learn dense representations of text, classification performance depended heavily on manually engineered features. Previous studies used a range of features, including semantic cue phrases, part-of-speech (POS) tags, and structural characteristics such as citation location and density (Teufel et al., 2006b; Dong & Schäfer, 2011;

Zhu et al., 2015). These studies improved the representation of citation contexts, but their generalizability remained limited, which constrained classification performance.

The application of deep learning has further improved citation intent classification. Neural networks can learn text representations directly, allowing models to capture semantic information more effectively (Mercier et al., 2020; Jiang & Chen, 2023). Researchers have also introduced multi-task learning frameworks that jointly optimize intent classification with related tasks, such as citation provenance and sentiment analysis (Cohan et al., 2019; Su et al., 2019; Yousif et al., 2019). Ensemble learning has likewise been used to combine the strengths of different models (Jiang, 2025). However, deep learning methods generally require high-quality annotated data, and existing datasets are largely limited to specific domains (Zhang et al., 2025), which restricts their large-scale application. LLMs provide another approach to addressing this data limitation. Recent studies have examined the use of zero-shot and few-shot prompting for citation intent classification (Kojima et al., 2022), reporting that LLMs can perform citation intent classification without extensive task-specific training data (Byers, 2025; Chatrinan et al., 2025; Koloveas et al., 2025). However, performance varies across LLM architectures, and accurately distinguishing complex citation intents remains challenging (Fogelson et al., 2025).

Although NLP advances have improved citation intent classification, its downstream applications in scientometrics remain limited. Fine-grained citation intents could help improve traditional citation-based metrics and provide additional information for research evaluation (Tahamtan & Bornmann, 2019). However, only a small number of studies have incorporated citation intent into scientometric analyses, for example, by re-evaluating node centrality after filtering citations by intent (Bezerra et al., 2025) or by examining disciplinary consensus through changes in the distribution of citation functions over time (Jurgens et al., 2018). Most studies continue to treat citation intent classification as a standalone NLP task (Iqbal et al., 2021), leaving its broader applications in scientometric analysis relatively unexplored.

## 2.3 Summary and Research Gap

Taken together, the literature shows that recombinant approaches based on the combinatorial analysis of cited journals remain widely used for measuring novelty because they can be applied across disciplines and to large-scale datasets. However, the different functions of citations may limit the validity of these traditional measures. Under the conventional equal-weight assumption, for example, a focal paper may contain many references that primarily provide background information. Treating all cited references equally as proxy knowledge units may therefore fail to distinguish background knowledge from knowledge that contributes more directly to the paper’s innovation. This limitation may in turn affect the reliability of scientometric analyses based on these measures.

To address this issue, this study proposes a novelty measurement framework that incorporates citation intents. Specifically, deep learning models are used to classify in-text citation contexts into fine-grained citation intents, and different ordinal weights are assigned to these intents. The weights are then incorporated into the graph-based novelty measurement procedure, relaxing the equal-weight assumption and allowing the contribution of citations to be differentiated according to their intents.

# 3. Methodology

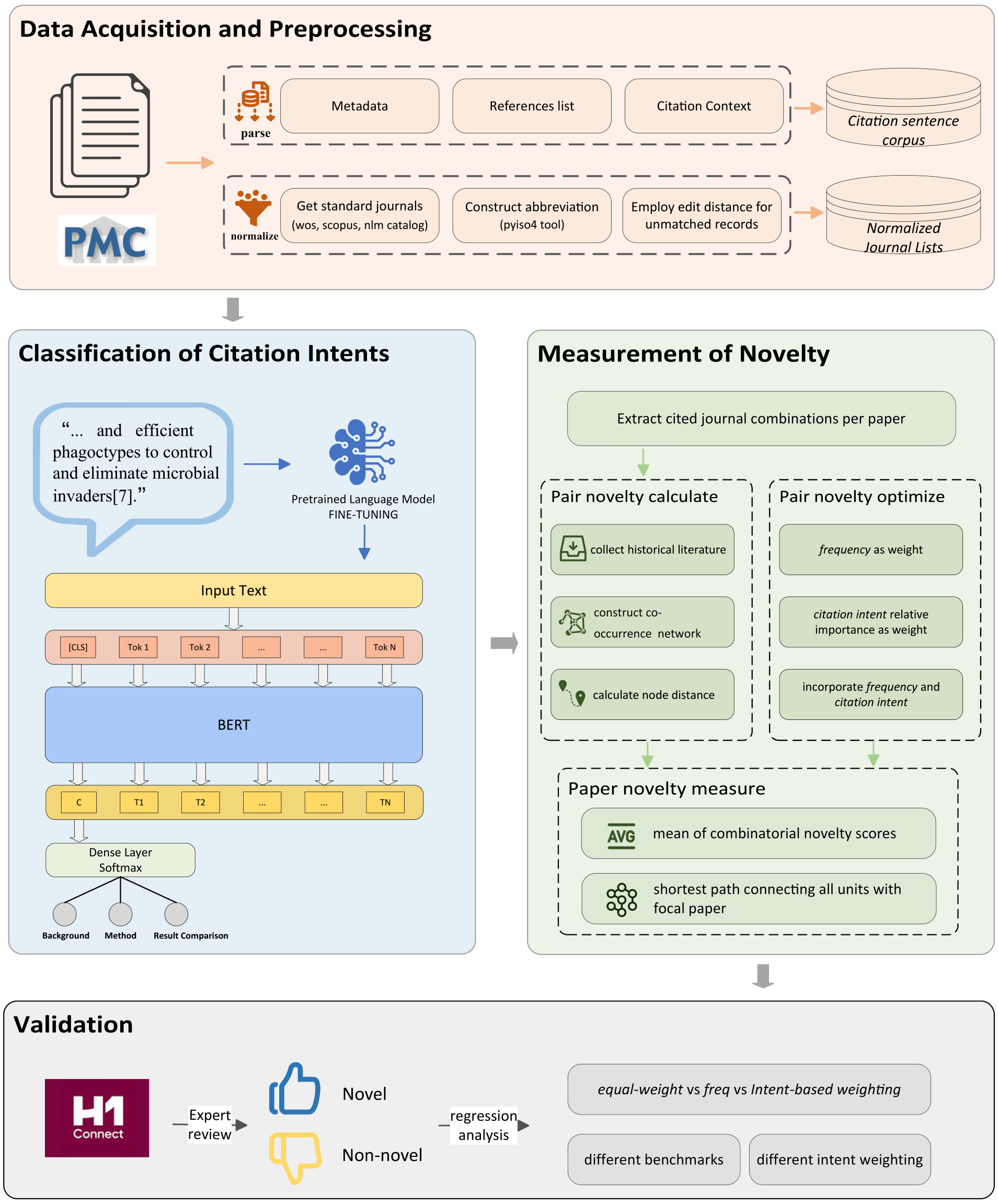

**Fig 1. Research framework for intent-integrated novelty measurement**

This study proposes a novelty measurement framework that incorporates citation intents, as illustrated in **Figure 1**. First, full-text articles were processed to extract reference lists and in-text citation contexts. The names of cited journals, which serve as proxy knowledge units, were then standardized. Next, a fine-tuned deep learning model was used to classify citation intents into three categories: Background, Method, and Result Comparison. The relative importance of these categories was represented using ordinal weights and incorporated into the graph-based calculation of combinatorial novelty, with citation frequency used as a baseline. Finally, the proposed intent-weighted measures were evaluated against expert judgments using an external benchmark dataset.

## 3.1 Data Acquisition and Preprocessing

This study uses the PMC database, a major open-access full-text archive for biomedical research. Its large collection of articles in XML format allows citation contexts and sentences to be extracted directly from full texts. Specifically, we downloaded the January 2026 snapshot of the PMC Open Access Subset and parsed the XML full texts. In addition to extracting metadata such as PMID and publication year, the data processing involved two main steps: normalizing cited references and extracting citation sentences.

First, we extracted the reference list of each paper while preserving the mapping between in-text citation markers and their corresponding cited journals. Many scientometric studies use structured metadata from external databases, such as Web of Science or OpenAlex, to obtain reference lists. Directly parsing XML full texts, however, preserves the locations and sequences of in-text citations, which are needed for citation intent analysis. A key challenge in parsing XML citations is the lack of standardized journal names. The same journal may appear under its full name or in different abbreviated forms (**Table 1**). If these differences are not addressed, they can introduce noise into citation-based novelty measures.

**Table 1. Examples of non-standardized journal citations in the biomedical domain**

| Standard journal name | Other format in references |
| --- | --- |
| The Annual Review of Immunology | *annual review in immunology; annual rev immunol; annu.rev.immunol;*<br>*annual.rev.immunol.; annu, rev immunol; annual reviews in immunology* |
| The Journal of American Science | *j american science; j of am sci; j.am. sci*<br>*american journal of sciences; j american sci.; the j am sci* |
| The Journal of Clinical Anesthestology | *j clin anesth; j clin anesthesial; j of clin anesth;*<br>*jclinanesth; j clin anest h; journal of clinical anesthesic* |

To standardize journal names, we compiled a journal dictionary containing 60,999 entries from the NLM Catalog, WoS, and Scopus. We then used the pyiso4 library[2] to generate standardized ISO 4 abbreviations and constructed a mapping between full journal names and their abbreviations. The normalization procedure first used exact string matching. Cited journals matching either a full name or an abbreviation in the dictionary were mapped to the corresponding standard full name. For unmatched entries, we calculated the Levenshtein edit distance between each journal name and the entries in the dictionary. Entries with a minimum edit distance below a predefined threshold were assigned to the closest dictionary match. Entries exceeding the threshold were retained in their original form to avoid data loss caused by omissions in the dictionary. We then excluded journals appearing fewer than five times in the PMC citation corpus. This process resulted in 324,173 normalized journal names, which were used as proxy knowledge units in the subsequent novelty calculations.

Second, we identified in-text citation markers in the XML full texts and extracted their surrounding contexts. The spaCy library[3] was used for sentence boundary detection to identify the sentences containing citations. We then linked these citation sentences to their corresponding normalized journal names using the mapping between citation markers and cited references established in the previous step. The resulting dataset contains citation sentence distributions for 2,518,183 academic papers and provides the textual features required for the downstream citation intent classification task.

[2] https://pypi.org/project/pyiso4/
[3] https://spacy.io/

## 3.2 Automatic Classification of Citation Intents

This study frames citation intent recognition as a sentence-level multi-class classification task. To train and evaluate the classification models, we use the publicly available corpus constructed by Cohan et al. (2019). The dataset contains 11,020 intent-annotated citation sentences from 6,627 papers in the computer science and biomedical domains. Citation intents are classified into three categories: Background, Method, and Result Comparison. Detailed definitions are provided in **Table 2**.

Our primary approach uses pre-trained language models (PLMs), which are fine-tuned on the citation intent classification task. To assess their performance, we compare PLMs with two groups of baseline methods: traditional machine learning (ML) models and large language models. For the ML baselines, citation sentences were represented using TF-IDF, followed by Chi-square-based feature selection. We then evaluated four conventional classifiers: Naive Bayes, Random Forest, K-Nearest Neighbors (KNN), and Support Vector Machine (SVM).

For PLMs, citation sentences were tokenized and processed through the corresponding pre-trained language model to obtain contextualized semantic representations. These representations were subsequently passed through a fully connected classification layer and a Softmax function to produce probability distributions over the three citation-intent categories. The models were optimized using a cross-entropy loss function. BERT was used as the baseline PLM, and DeBERTa, BioBERT, and SciBERT were included to represent improved architectures and domain-specific pre-training. To facilitate comparison, the main training hyperparameters were kept consistent across PLMs. Specifically, the learning rate was set to $1 \times 10^{-5}$, training was conducted for 10 epochs, and the dropout rate was set to 0.3.

For the LLM baselines, we evaluated two model families, LLaMA and Qwen, with two parameter scales for each family: LLaMA-3.1-8B, LLaMA-3.3-70B, Qwen2.5-32B, and Qwen2.5-72B. These models were evaluated using zero-shot prompting with the temperature set to 0 to ensure deterministic outputs. API-based commercial models such as GPT and Claude were not included because the selected classifier is intended for large-scale inference across the full PMC corpus. Using externally hosted commercial models at this scale would require substantial token consumption and incur considerable costs, making the computational requirements difficult to control. All experiments were conducted on a server equipped with two NVIDIA A40 GPUs.

To evaluate model performance and reduce the risk of overfitting, the dataset was divided into training, validation, and test sets at an 8:1:1 ratio. Model selection was based on validation performance across training epochs, and the selected models were then evaluated on the held-out test set. After comparing the three groups of methods, the best-performing model was applied to the full PMC dataset to infer the citation intent of each citation sentence. These sentence-level predictions were then linked to the corresponding cited journals, allowing us to identify the citation-intent information associated with each knowledge unit in a focal paper. This information was subsequently incorporated into the citation-intent-weighted novelty measurement framework.

**Table 2. Categories and definitions of citation intents (adapted from Cohan et al., 2019)**

| Intent | Definition | Examples |
| --- | --- | --- |
| Background | The citation provides foundational context regarding a specific problem, concept, methodology, or the broader significance of the research topic within the domain. | A series of genes (termed exo) involved in succinoglycan biosynthesis have been cloned and sequenced (10, 11, 12, 67, 68, 103, 113). |
| Method | The citation indicates the direct adoption or utilization of a specific methodology, analytical tool, experimental approach, or dataset from the referenced work. | We used an active contour algorithm [10] to segment the organs from 340 coronal slices over the two patients. |
| Result Comparison | The citation compares or contrasts the empirical findings and experimental outcomes of the focal study with those documented in previous research. | This is in keeping with the report of Blickstein et al[3,15] which showed that the higher the combined twin birthweight the less likely it … |

## 3.3 Computation of the Baseline Combinatorial Novelty of Papers

Grounded in recombinant innovation theory, this section describes the baseline calculation of novelty before incorporating citation-intent weights. The focal paper is used as the unit of analysis, with its cited journals serving as proxy knowledge units. The measurement involves two steps: first, calculating the pairwise combinatorial novelty between knowledge units within each paper; second, aggregating these pairwise scores into a document-level novelty measure.

To calculate combinatorial novelty, we assess the difficulty of recombining knowledge based on its historical patterns of co-occurrence. For each focal paper, we constructed a historical knowledge network using the reference lists of articles published within the five-year period preceding the focal paper's publication. Nodes represent cited journals, and edges represent co-citation relationships within the same historical document. Based on this network, the combinatorial novelty between two nodes, $i$ and $j$, is measured using their shortest topological distance, as follows:

$$Novelty_{i,j} = 1 - \frac{1}{d(i,j) + 1} \tag{1}$$

where $d(i,j)$ denotes the distance between nodes $i$ and $j$ in the historical network, calculated using Dijkstra's algorithm. A distance of 1 indicates a direct connection, meaning that the two journals have co-occurred in a historical document. A greater distance indicates that more intermediate nodes are needed to connect the two knowledge units and therefore reflects greater recombination difficulty. Thus, larger topological distances correspond to greater separation between knowledge elements in the knowledge network and result in higher novelty scores. The fractional transformation in the formula bounds the resulting score within the [0.5, 1) interval.

The pairwise combinatorial novelty scores are then aggregated into a document-level measure. Traditional aggregation methods, such as the mean or selected quantiles, provide straightforward baseline measures but do not explicitly account for the structural relationships among the knowledge units in a focal paper. We therefore use the graph-based Cognitive Traversal Distance (CTD) approach (Xiang et al., 2026). The focal paper is represented as a fully connected graph in which each node corresponds to a knowledge unit and the distance between two nodes represents their combinatorial novelty. The algorithm identifies the path with the minimum total distance that visits every node exactly once, analogous to the Traveling Salesperson Problem (TSP). The length of this optimal path is used as the document-level novelty measure. Previous work has shown that CTD-based aggregation can provide a more accurate representation of academic innovativeness than traditional aggregation strategies such as the mean or selected quantiles (Xiang et al., 2026). To further examine the role of the aggregation strategy, we also calculate the mean combinatorial novelty as a comparative baseline.

## 3.4 Intent-Weighted Computation of the Combinatorial Novelty of Papers

The baseline combinatorial novelty metric measures the structural distance between knowledge units but assumes that all knowledge units contribute equally to the focal paper. This does not account for differences in their roles in constructing the paper’s knowledge base. For example, a cited reference may be used only to provide background information, whereas another may provide a method directly adopted in the study. The latter has a more direct contribution to the paper’s research content.

Building on this rationale, we incorporate citation intents to differentiate the importance of knowledge units. Let the baseline combinatorial novelty between knowledge units $i$ and $j$, as derived in Section 3.3, be denoted by $Novelty_{i,j}^{base}$. For a given knowledge unit $i$, we assume that citations with different intents make different contributions to a paper’s knowledge construction. Method citations represent the direct adoption of research procedures and therefore receive the highest weight. Result Comparison citations provide evidence for evaluating the focal study, while Background citations mainly establish contextual knowledge and receive a lower weight. Accordingly, citation intents are assigned ordinal weights of {3, 2, 1} for Method, Result Comparison, and Background, respectively. If a knowledge unit is cited multiple times with different intents, its highest intent value is used as its overall intent weight, denoted by $intent_i$. In addition to citation intent, we consider the mention frequency of each cited journal as a complementary measure of its importance within the focal paper. For a given knowledge unit $i$, let its total mention frequency within the focal paper be denoted by $freq_i$.

Citation frequency and citation intent capture different aspects of a knowledge unit’s importance. Citation frequency reflects how prominently a knowledge unit appears in the focal paper, whereas citation intent reflects its role in the research process. To combine these two dimensions, we apply a logarithmic transformation to citation frequency and multiply it by the intent weight. Specifically, the logarithmic transformation allows repeated mentions to increase the weight while reducing the marginal effect of additional mentions. The multiplicative form preserves the distinct roles of the two dimensions by treating citation frequency and citation intent as separate factors, rather than assuming that their weights are directly comparable and additively substitutable. The resulting importance weight of knowledge unit $i$ is defined as:

$$w_i = (1 + \ln freq_i) \cdot intent_i \tag{2}$$

After calculating the importance weights for all knowledge units, we use them to adjust the baseline combinatorial novelty of each knowledge pair. Because each pair consists of two knowledge units, their importance weights need to be incorporated jointly. We use their geometric mean to obtain a symmetric pairwise weight that balances the importance of the two knowledge units on a multiplicative scale, while avoiding the magnitude inflation that would result from directly multiplying the two weights. The final intent-weighted combinatorial novelty, denoted by $Novelty_{i,j}^{w}$, is formulated as follows:

$$Novelty_{i,j}^{w} = Novelty_{i,j}^{base} \cdot \sqrt{w_i \cdot w_j} \tag{3}$$

To distinguish the effects of mention frequency and citation intent, we also construct baseline weighting strategies that use each feature separately. In Section 4.4, we further conduct sensitivity analyses to examine the robustness of the novelty measures to alternative intent-weight specifications and functional forms.

## 3.5 Validation of Novelty Measures

To evaluate the proposed novelty measures, we use the F1000Prime dataset as an external benchmark. F1000 is a post-publication recommendation system for biomedical literature in which experts assign one or more evaluative tags to recommended papers (**Table 3**). Following the classification used by Bornmann et al. (2019), we define a paper as novel if it receives at least one of four tags: interesting hypothesis, new finding, technical advance, or novel drug target. Papers that receive none of these tags are classified as non-novel. We collected F1000 evaluation records for papers published between 2010 and 2020 and matched them with papers in our PMC dataset. This resulted in a corpus of 21,610 articles, including 19,365 novel and 2,245 non-novel papers.

We use a Probit regression model to examine the relationship between the computed novelty measures and expert evaluations. The binary novelty classification from the F1000 evaluations serves as the dependent variable, coded as 1 for novel and 0 for non-novel. The proposed novelty measures are included as the main independent variables. We control for publication year fixed effects and several paper-level characteristics, including the number of authors, collaborating countries, affiliated institutions, and cited references. Because these count variables are typically right-skewed, we apply a natural logarithmic transformation to reduce the influence of extreme values and improve the stability of the estimates.

To address the class imbalance in the evaluation dataset, where novel papers substantially outnumber non-novel papers, we apply random undersampling to the majority class within each publication year. This produces a 1:1 ratio of novel and non-novel papers within each year and reduces potential bias associated with the imbalanced sample. We evaluate the regression results by examining the direction and statistical significance of the coefficients of the main novelty measures, which indicates whether the measures are positively associated with the external novelty assessment. We also report the Area Under the Receiver Operating Characteristic Curve (AUC) to assess the ability of the regression models to distinguish between novel and non-novel papers.

**Table 3. F1000 Expert Tags, Definitions, and Novelty Classification**

| | Tag | Definition |
| --- | --- | --- |
| | interesting hypothesis | article presents an interesting hypothesis |
| | new finding | article presents original data, models or hypotheses |
| novel | novel drug target | article suggests new targets for drug discovery |
| | technical advance | article introduces a new practical/theoretical technique, or novel use of an existing technique |
| | confirmation | article validates previously published data or hypotheses |
| | controversial | article challenges established dogma |
| non-novel | good for teaching | key article in a field and/or is well written |
| | negative/null results | article has null or negative findings |
| | refutation | article disproves previously published data or hypotheses |

Note: The novel and non-novel classifications are derived by the authors based on the criteria proposed by Bornmann et al. (2019) and are not classifications provided by F1000.

# 4. Results

This section first compares the citation intent classification models and identifies the best-performing model for large-scale inference. It then examines the distribution of citation intents and their effects on document-level novelty measures. Finally, the proposed intent-weighted measures are evaluated against an external expert benchmark, followed by sensitivity analyses to assess their robustness.

## 4.1 Performance of Citation Intent Classification

We evaluated all models on the held-out test set using macro-averaged Precision, Recall, and F1-score. The results are reported in **Table 4**. Among the traditional ML models, KNN achieved the lowest performance, with an F1-score of 0.709. Naive Bayes performed slightly better, while Random Forest and SVM achieved higher F1-scores of 0.785 and 0.789, respectively. All four ML models had F1-scores below 0.80, indicating that these models may have limited ability to capture the contextual and semantic information in citation sentences.

PLMs generally performed better than the traditional ML models. BERT achieved an F1-score of 0.836, while DeBERTa improved this to 0.856, suggesting that its contextual representations and model architecture provide advantages for this task. BioBERT achieved an F1-score of 0.821 despite its domain-specific pretraining on biomedical literature. One possible explanation is the heterogeneous domain composition of the Cohan et al. (2019) corpus, which includes citation sentences from both computer science and biomedical literature. Pretraining primarily on biomedical texts may therefore result in a domain mismatch for citation sentences from computer science. In contrast, SciBERT was pretrained on a corpus containing both biomedical and computer science literature, with approximately 82% biomedical and 18% computer science content. Its pretraining corpus therefore more closely matches the domains represented in the classification dataset. SciBERT achieved the highest overall performance, with a Precision of 0.866, Recall of 0.862, and F1-score of 0.864.

The LLMs showed lower and more variable performance than the PLMs. Among the four models, Qwen2.5-32B achieved the highest F1-score of 0.768, followed by Qwen2.5-72B (0.764), Llama-3.3-70B (0.700), and Llama-3.1-8B (0.624). Increasing parameter size therefore did not consistently improve classification performance within either model family. The LLMs also did not consistently outperform the traditional ML models, with only the two Qwen models achieving higher F1-scores than Naïve Bayes and KNN. Overall, the zero-shot LLMs evaluated here did not show a clear advantage over the other approaches for this citation intent classification task.

Several factors may help explain the lower performance of the zero-shot LLMs compared with the fine-tuned PLMs. First, this is a narrowly defined three-class classification task in which distinguishing Background, Method, and Result Comparison depends on fine-grained patterns in citation contexts. Fine-tuned PLMs can learn task-specific decision boundaries from annotated examples, an advantage also reported in specialized NLP tasks and citation intent classification (Naguib et al., 2024; Koloveas et al., 2025). By contrast, the LLMs in this study were evaluated without supervised task-specific adaptation. Their general language understanding and reasoning capabilities therefore do not necessarily translate into better performance on this task (Rostam & Kertész, 2025). Second, zero-shot LLM performance can depend on prompt formulation and other prompting choices (Zhao et al., 2021), while few-shot demonstrations can provide additional task-specific information (Min et al., 2022). We did not systematically examine alternative prompts or few-shot configurations, which may improve LLM performance. These results should therefore be interpreted as a comparison between zero-shot LLM inference and task-specific fine-tuned PLMs, rather than as a general comparison between the two model types.

To further assess the reliability of the selected classifier in the PMC corpus, we conducted a manual evaluation using citation sentences sampled from the model predictions. After applying SciBERT to the PMC corpus, we randomly sampled 100 citation sentences from each predicted intent category, yielding 300 sentences in total. Each sentence was manually examined to determine whether its predicted intent was consistent with the human assessment. The manual assessment agreed with the model prediction for 283 of the 300 sentences, corresponding to an overall agreement rate of 94.3%. The agreement rates were 97.0% for Background, 92.0% for Method, and 94.0% for Result Comparison. These results provide additional evidence that the classification performance observed on the Cohan et al. (2019) benchmark transfers reasonably well to the PMC corpus.

Based on these results, we applied the fine-tuned SciBERT model to infer citation intents across the full PMC dataset. The sentence-level predictions were then linked to the corresponding cited journals to obtain citation-intent information for each knowledge unit within each focal paper.

**Table 4. Performance of automated citation intent classification models**

| Model Type | Specific Model | Precision | Recall | $F_1$ |
| --- | --- | --- | --- | --- |
| Traditional ML | Naïve Bayes | 0.727 | 0.772 | 0.744 |
| | Random Forest | 0.834 | 0.759 | 0.785 |
| | KNN | 0.773 | 0.682 | 0.709 |
| | SVM | 0.805 | 0.782 | 0.789 |
| PLMs | BERT | 0.828 | 0.845 | 0.836 |
| | DeBERTa | 0.839 | 0.879 | 0.856 |
| | BioBERT | 0.807 | 0.862 | 0.821 |
| | SciBERT | 0.866 | 0.862 | 0.864 |
| LLMs | Llama-3.1-8B | 0.712 | 0.596 | 0.624 |
| | Qwen2.5-32B | 0.796 | 0.759 | 0.768 |
| | Llama-3.3-70B | 0.763 | 0.717 | 0.700 |
| | Qwen2.5-72B | 0.788 | 0.754 | 0.764 |

## 4.2 Distribution of Citation Intents and Novelty Scores

Following the classification process described in Section 4.1, we inferred citation intents for all papers in the dataset. **Figure 2** presents the distribution of these intents. Most cited knowledge units are associated with the Background intent, whereas Method and Result Comparison account for much smaller proportions. This imbalance illustrates a limitation of the equal-weight assumption: knowledge units that contribute more directly to a paper’s research may be given the same weight as those cited mainly for background information. Incorporating citation intent allows these differences to be reflected in the novelty measure. In addition, a comparison of subplots (b) and (c) with (e) and (f) shows that relatively few knowledge units are cited exclusively for Method or Result Comparison. A single knowledge unit, such as a cited journal, is therefore often cited multiple times for different purposes within the same paper. As described in Section 3.4, we address this by using the maximum intent value across its occurrences as the intent weight of the knowledge unit.

To examine how intent weighting affects paper-level novelty, we compared the overlap between the baseline and intent-weighted measures across four percentile intervals: Top 1%, Top 10%, Bottom 1%, and Bottom 10% (**Figure 3**). The overlap is relatively low for the Top 1% and Bottom 1% groups, while the overlap for the Top 10% and Bottom 10% groups is around 60% on average. These results indicate that incorporating citation intent changes the relative ranking of papers, particularly at the extremes of the novelty distribution. One possible explanation is that papers that cite a wide range of sources primarily for background purposes receive lower novelty scores when these citations are assigned lower weights. The effect is not uniform across papers and appears to be more pronounced among papers located at the upper and lower ends of the baseline novelty distribution.

To further examine these ranking changes, we tracked the movement of papers originally ranked in the Top 10% and Bottom 10% and mapped them onto the decile distribution of the intent-weighted measure (**Figures 4** and **5**). As shown in **Figure 4**, 63.4% of the papers originally in the Top 10% remain in the Top 10%, while a substantial proportion move to lower deciles, with some falling to the 50th–60th percentile or below. This pattern is consistent with the view that intent weighting reduces the novelty scores of papers whose high baseline scores are partly driven by broad citation of background literature. **Figure 5** shows that most papers originally in the Bottom 10% remain within the same range, while approximately 20% move to higher novelty percentiles. Thus, incorporating citation intent affects both upward and downward movements in the novelty ranking rather than simply reducing the scores of highly ranked papers.

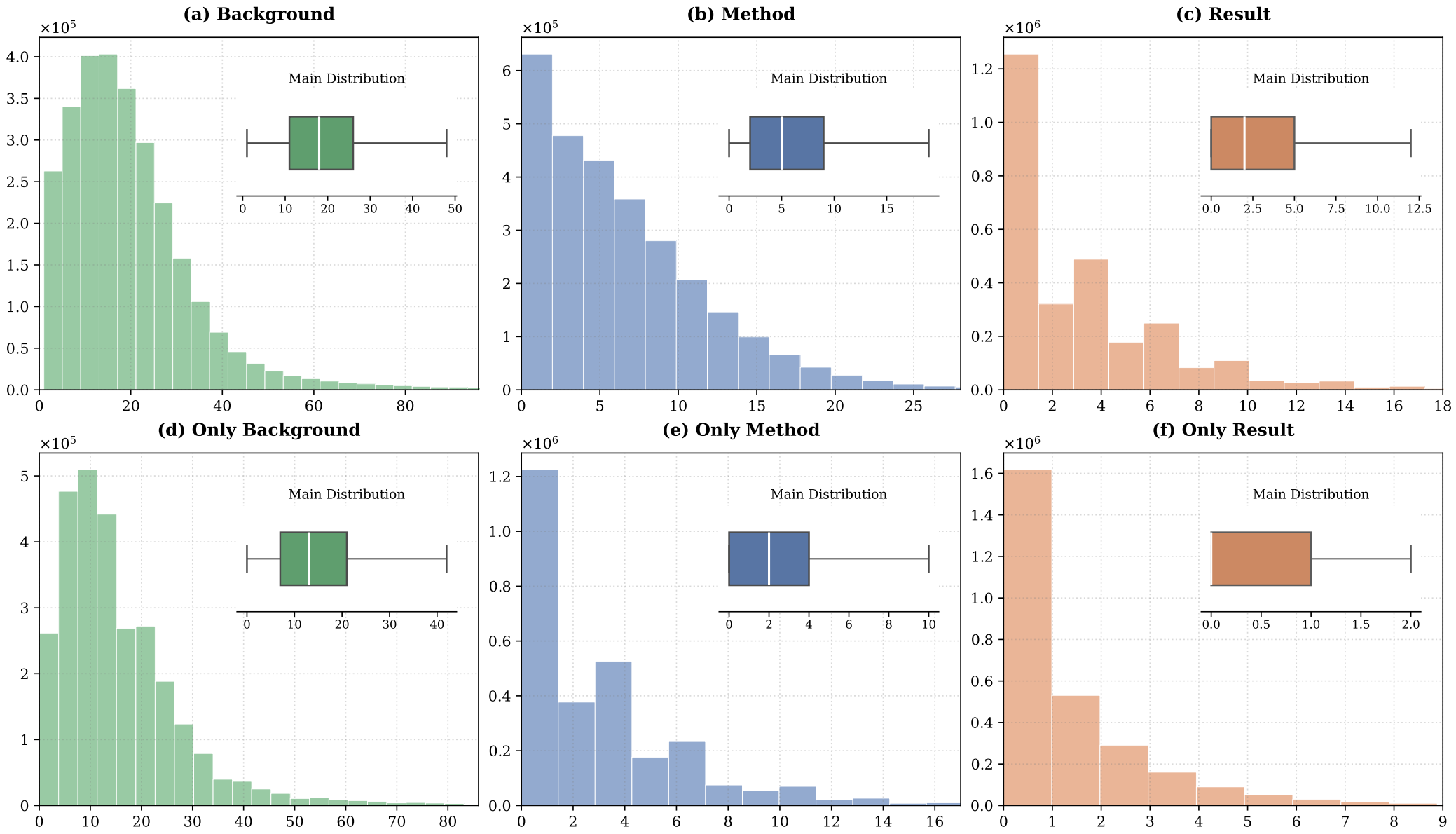

**Fig 2. Frequency distribution of citation intents across papers.** The horizontal axis represents the number of cited references, and the vertical axis indicates the corresponding number of papers. *Background*, *Method*, and *Result Comparison* denote the distribution of citation counts for these three primary intent categories within a single paper. *Only Background*, *Only Method*, and *Only Result* represent journals cited exclusively for contextual background, methodological adoption, or result comparison, respectively.

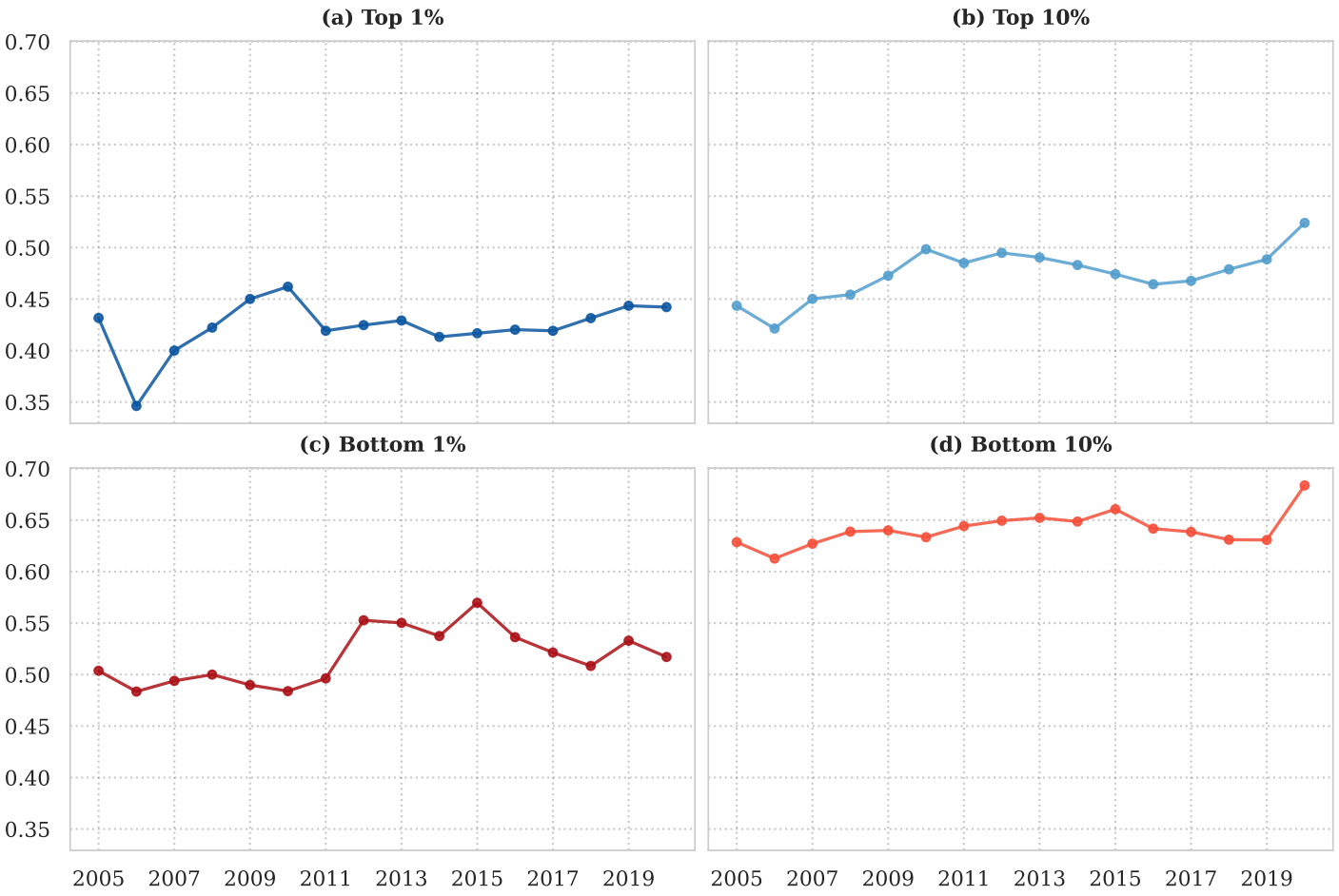

**Fig 3. Set overlap (Jaccard similarity) across specific novelty percentiles before and after integrating citation intents**

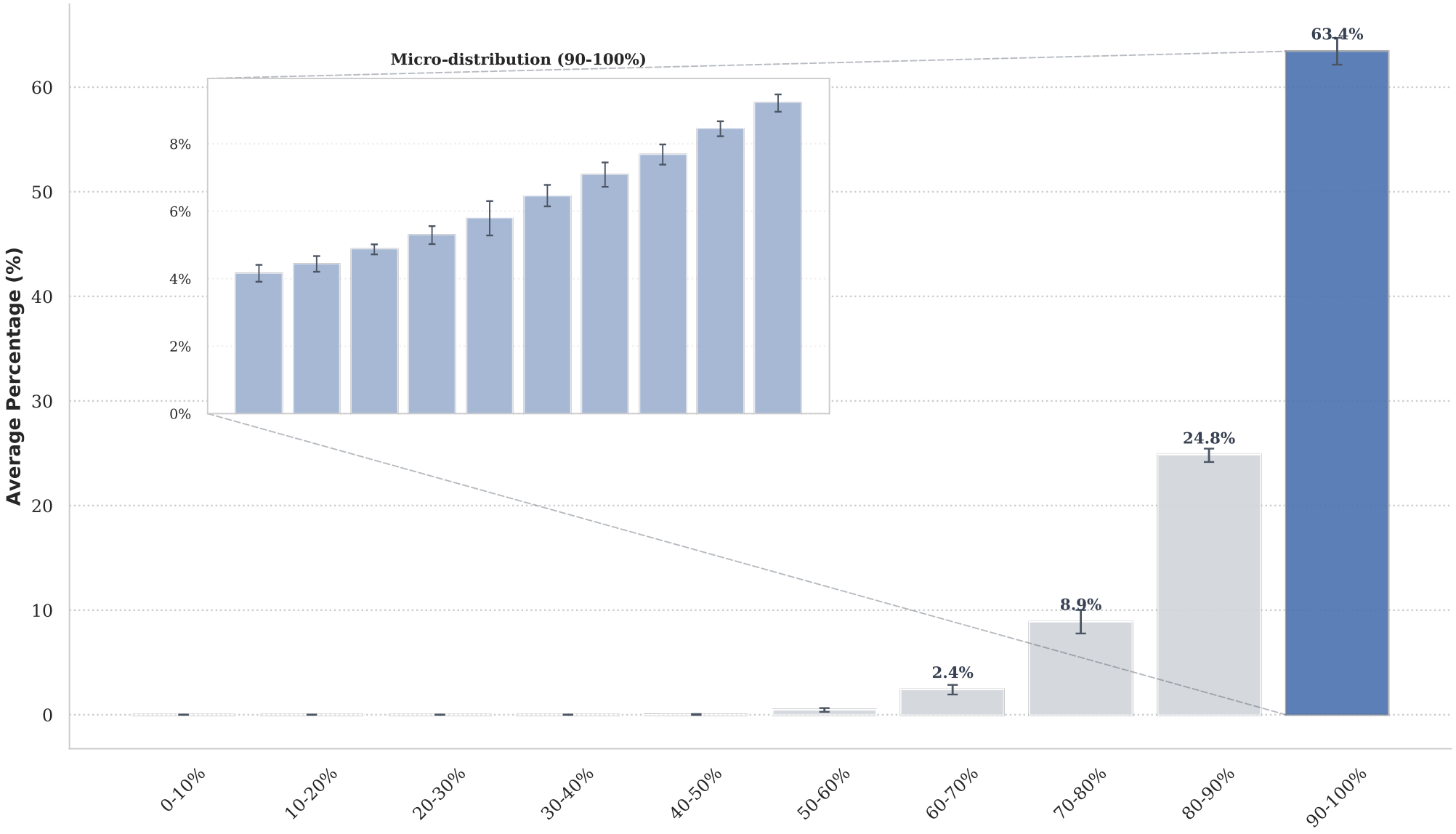

**Fig 4. Rank distribution of the original Top 10% papers under the intent-weighted novelty metric**

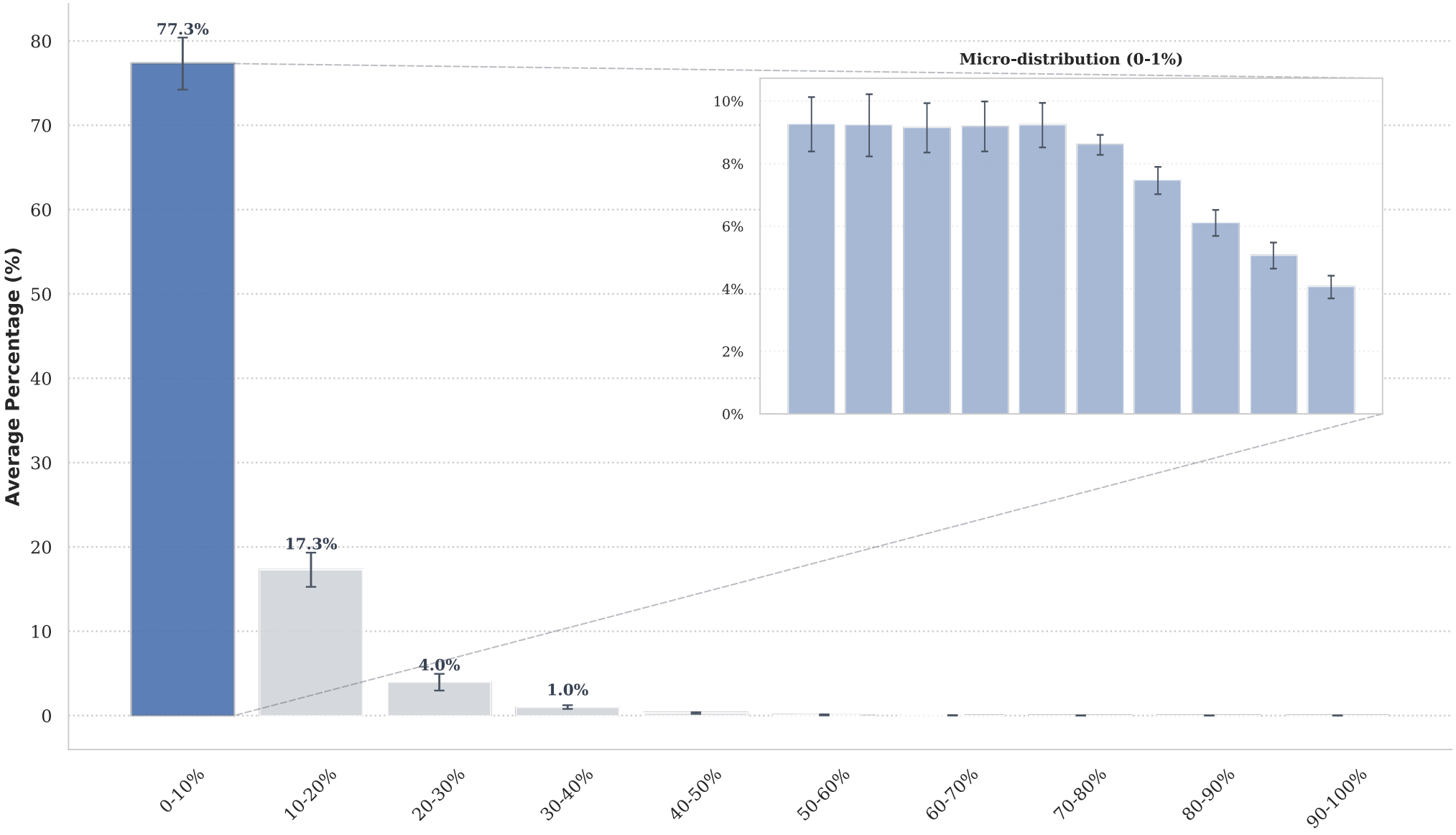

**Fig 5. Rank distribution of the original Bottom 10% papers under the intent-weighted novelty metric**

## 4.3 Validation of Novelty Metrics

To examine how citation intent affects the relationship between novelty measures and expert evaluations, we employed Probit regression models. The main regression results are reported in **Table 5**. CTD and Mean represent two alternative document-level aggregation methods. Four weighting strategies are considered: *ori*, the equal-weight baseline; *freq*, incorporating citation mention frequency; *intent*, incorporating citation intent; and *both*, incorporating both frequency and intent.

The results show different patterns across the two aggregation methods. Under the CTD framework, all four novelty measures have positive and statistically significant coefficients, indicating a positive association between measured novelty and the probability of being classified as novel by the expert benchmark. Incorporating citation intent is associated with a higher AUC, which increases from 0.666 for *ori* to 0.683 for *intent*. By comparison, incorporating citation frequency alone produces little change in either AUC or Pseudo $R^2$, with the AUC increasing only from 0.666 to 0.667. Combining frequency and intent yields an AUC of 0.685, only slightly higher than that of *intent* (0.683), while its Pseudo $R^2$ is slightly lower (0.071 versus 0.073). Overall, these results indicate that incorporating citation intent produces a clearer positive relationship between the measured novelty and the external novelty assessment than incorporating citation frequency alone, while the additional contribution of citation frequency beyond citation intent is limited under the CTD framework.

The Mean framework shows a different pattern. The *ori* and *freq* measures have significant negative coefficients. This negative association may partly reflect a limitation of mean-based aggregation: by averaging pairwise novelty scores, the Mean measure can obscure the global structural configuration of knowledge units and may therefore distort the paper-level novelty signal (Xiang et al., 2026). The *intent* and *both* measures, however, have positive and statistically significant coefficients. Thus, incorporating citation intent changes the direction of the association with the external novelty benchmark from negative to positive, bringing the relationship into the expected direction. At the same time, we observe that the corresponding AUC values do not increase:

the AUC decreases from 0.691 for *ori* to 0.665 for *intent* and 0.666 for *both*, while Pseudo $R^2$ decreases from 0.077 to 0.059 for both intent-based specifications. This difference arises from the distinct statistical meanings of the coefficient and AUC: the coefficient indicates the direction and statistical association between an independent variable and the dependent variable, whereas AUC measures the discriminative capacity of the overall regression model. These two measures therefore assess different aspects of model results and do not necessarily change in the same direction. For the evaluation of a novelty measure, its directional alignment with the external novelty assessment is a primary consideration, while the overall discriminative capacity provides complementary evidence. Thus, while citation intent does not improve the overall discriminative capacity of the Mean-based regression model, it substantially improves the directional alignment of the resulting novelty measure with the external novelty benchmark.

To examine whether these patterns depend on the underlying pairwise novelty formulation, we replaced the original pairwise novelty measure with the formulation proposed by Lee et al. (2015) and repeated the validation procedure. The results are reported in **Table 6**. Under the CTD framework, the *ori* and *freq* measures have negative and statistically significant coefficients, whereas the *intent* and *both* measures have positive and statistically significant coefficients. Under the Mean framework, the *ori* and *freq* measures again have significant negative coefficients. The *intent* coefficient is negative but statistically insignificant (−0.032), while the *both* coefficient is positive. Thus, incorporating citation intent reduces the magnitude of the negative association observed for the unweighted measure.

Overall, **Tables 5** and **6** demonstrate the benefits of incorporating citation intent into novelty measurement. Under the CTD framework, citation-intent weighting improves the model's ability to discriminate between novel and non-novel papers, as reflected by the increase in AUC. Under the Mean framework, where the baseline measure shows a negative association with the expert assessment, incorporating citation intent weakens the negative association and brings the measured novelty into closer alignment with the external novelty assessment.

**Table 5. Alignment of novelty metrics with the F1000 expert benchmark**

| | **CTD** | | | | **Mean** | | | |
|---|---|---|---|---|---|---|---|---|
| | (1) | (2) | (3) | (4) | (5) | (6) | (7) | (8) |
| ori | $0.011^{**}$ | | | | $-3.479^{***}$ | | | |
| | (0.004) | | | | (0.336) | | | |
| freq | | $0.013^{***}$ | | | | $-0.541^{***}$ | | |
| | | (0.003) | | | | (0.130) | | |
| intent | | | $0.028^{***}$ | | | | $0.223^{**}$ | |
| | | | (0.003) | | | | (0.096) | |
| both | | | | $0.016^{***}$ | | | | $0.133^{**}$ |
| | | | | (0.002) | | | | (0.043) |
| Pseudo $R^2$ | 0.059 | 0.060 | 0.073 | 0.071 | 0.077 | 0.061 | 0.059 | 0.059 |
| AUC | 0.666 | 0.667 | 0.683 | 0.685 | 0.691 | 0.669 | 0.665 | 0.666 |
| Obs. | 4,490 | 4,490 | 4,490 | 4,490 | 4,490 | 4,490 | 4,490 | 4,490 |

Note: $^{*}p<0.05$, $^{**}p<0.01$, $^{***}p<0.001$.

**Table 6. Regression results using an alternative combinatorial novelty baseline (Lee et al., 2015)**

| | CTD | | | | Mean | | | |
| --- | --- | --- | --- | --- | --- | --- | --- | --- |
| | (1) | (2) | (3) | (4) | (5) | (6) | (7) | (8) |
| ori | $-0.015^{*}$ | | | | $-9.229^{***}$ | | | |
| | (0.006) | | | | (0.604) | | | |
| freq | | $-0.011^{*}$ | | | | $-2.008^{***}$ | | |
| | | (0.005) | | | | (0.236) | | |
| intent | | | $0.019^{***}$ | | | | -0.032 | |
| | | | (0.005) | | | | (0.161) | |
| both | | | | $0.012^{***}$ | | | | 0.059 |
| | | | | (0.003) | | | | (0.056) |
| Pseudo $R^2$ | 0.059 | 0.059 | 0.061 | 0.060 | 0.101 | 0.070 | 0.058 | 0.058 |
| AUC | 0.668 | 0.667 | 0.666 | 0.666 | 0.722 | 0.681 | 0.666 | 0.666 |
| Obs. | 4,490 | 4,490 | 4,490 | 4,490 | 4,490 | 4,490 | 4,490 | 4,490 |

Note: $^{*}p<0.05$, $^{**}p<0.01$, $^{***}p<0.001$.

## 4.4 Sensitivity and Robustness Analyses

### 4.4.1 Validation Using an Alternative Dataset

To further examine the robustness of the proposed measurement framework across different evaluation settings, we constructed an alternative benchmark using the open peer-review reports of *Nature Communications* (NC). Unlike the F1000Prime dataset, which provides structured expert tags that can be used to identify novelty-related evaluations, the NC dataset does not provide a standardized novelty label. We therefore constructed a review-based proxy for reviewer-perceived novelty from the textual content of peer-review reports. Specifically, we identified sentences in which reviewers explicitly evaluated the novelty or innovativeness of the reviewed manuscripts and classified these evaluations as positive or negative. These review-based evaluations were then used to construct a binary novelty classification for the validation analysis.

To identify and classify novelty-evaluative sentences, we adopted the complete procedure developed by Yang and Zhang (2026). The procedure first uses predefined rules to identify potentially relevant sentences, and then applies a fine-tuned SciBERT classifier to distinguish novelty-evaluative sentences from other sentences. It subsequently classifies the identified novelty evaluations as positive or negative using a lexicon-based matching procedure. The SciBERT classifier was trained and evaluated on a manually annotated corpus and achieved an accuracy of 0.88 and a macro-F1 score of 0.92. We applied this procedure to the peer-review reports of 15,084 NC papers that could be matched to records in the PMC dataset. Examples of the identified statements are provided in **Table 7**.

For the validation, we classified a paper as novel if its peer-review reports contained at least K positive novelty-evaluative statements, where K denotes the minimum number of positive novelty-evaluative statements required for a paper to be classified as novel. We set $K = 2$ in the primary analysis. This criterion was used to identify papers for which novelty was positively emphasized more than once, either by the same reviewer or by multiple reviewers. Based on this criterion, 3,132 papers were classified as novel. To address the resulting class imbalance, we used stratified random sampling by publication year to construct a matched comparison group. We then applied the same Probit regression framework used for the F1000Prime benchmark to examine the relationship between the novelty measures and the review-based novelty classification.

As shown in **Table 8**, under the CTD aggregation approach, incorporating citation intent is associated with stronger alignment between the novelty measures and the review-based benchmark.

The intent-weighted specification achieves higher discriminative performance than the equal-weight baseline, whereas incorporating citation frequency alone does not produce a comparable improvement. Under the Mean aggregation approach, the estimated coefficients are generally negative, although incorporating citation intent reduces the magnitude of the negative association. We also repeated the analysis using the alternative combinatorial novelty formulation proposed by Lee et al. (2015), and the results show broadly similar patterns.

To examine whether the findings depend on the threshold used to define reviewer-perceived novelty, we further varied the minimum number of positive novelty-evaluative statements required for a paper to be classified as novel, considering $K=3$, $K=4$, and $K=5$. The corresponding results remain broadly consistent with those obtained using $K=2$, indicating that the main findings are not driven solely by the specific threshold adopted to construct the review-based novelty proxy.

**Table 7. Illustrative examples of novelty-affirming sentences from NC peer-review reports**

| Paper ID | Novelty-affirming sentences |
| --- | --- |
| ncomms12040 | While building on a wide foundation of previous results, the synthesis of the results presented in this manuscript is quite novel and of direct interest to the community. (from reviewer 1) |
| ncomms11625 | The finding of this gene is very exciting as is a new gene related with dormancy. (from reviewer 2)<br>In summary, I believe this MS represent a novel and extensive piece of research and is worthy of publication in Nature Communications. (from reviewer 3) |
| ncomms12076 | In the present work, they characterized Msk2, a novel target of miR-93, as a key mediator of chromatin remodeling and a novel target in diabetic nephopathy. (from reviewer 3)<br>This is an original and novel study. (from reviewer 3) |

**Table 8. Alignment of novelty metrics with the NC expert benchmark**

| | CTD | | | | Mean | | | |
| --- | --- | --- | --- | --- | --- | --- | --- | --- |
| | (1) | (2) | (3) | (4) | (5) | (6) | (7) | (8) |
| ori | $0.064^{***}$ | | | | $-4.557^{***}$ | | | |
| | (0.005) | | | | (0.357) | | | |
| freq | | $0.047^{***}$ | | | | $-1.489^{***}$ | | |
| | | (0.004) | | | | (0.123) | | |
| intent | | | $0.035^{***}$ | | | | -0.046 | |
| | | | (0.003) | | | | (0.077) | |
| both | | | | $0.019^{***}$ | | | | $-0.121^{***}$ |
| | | | | (0.002) | | | | (0.035) |
| Pseudo R2 | 0.041 | 0.039 | 0.043 | 0.035 | 0.040 | 0.048 | 0.020 | 0.021 |
| AUC | 0.638 | 0.635 | 0.642 | 0.630 | 0.626 | 0.625 | 0.595 | 0.598 |
| Obs. | 6,264 | 6,264 | 6,264 | 6,264 | 6,264 | 6,264 | 6,264 | 6,264 |

Note: $^{*}p<0.05$, $^{**}p<0.01$, $^{***}p<0.001$.

### 4.4.2 Sensitivity to Citation-Intent Weighting Specifications

In the baseline specification, citation intents are assigned ordinal weights of {3, 2, 1} to Method, Result Comparison, and Background, respectively. This section examines the sensitivity of the results to alternative intent-weight specifications.

First, we examined whether the results are sensitive to the magnitude of different intent weights. Specifically, we increased the weight gradient from {3, 2, 1} to {5, 3, 1} and repeated the validation procedure. As shown in Panel A of **Table 9**, the intent-weighted specifications retain positive and statistically significant coefficients under both CTD and Mean aggregation. The relative patterns between the two aggregation methods, as well as the comparison between incorporating citation intent alone and jointly incorporating citation intent and citation frequency, remain consistent with those reported in **Table 5**. These results indicate that the main empirical patterns are not sensitive to a moderate increase in the differences between intent weights.

Second, we examined the sensitivity of the results to the weights assigned to individual citation intents by varying one intent weight while keeping the other two unchanged. Specifically, we considered two alternative weighting schemes, {5, 2, 1} and {3, 5, 1}, which increase the weights assigned to Method and Result Comparison, respectively. The corresponding results are reported in Panels B and C of Table 9. Relative to the baseline results in **Table 5**, under CTD aggregation, increasing the Method weight leads to higher AUC values for both the *intent* and *both* specifications, whereas increasing the Result Comparison weight leads to lower AUC values for these specifications. Under Mean aggregation, increasing the Method weight produces relatively small changes, whereas increasing the Result Comparison weight changes the coefficients of both the *intent* and *both* specifications from positive and statistically significant to negative. The coefficient for the *both* specification is no longer statistically significant.

Taken together, these results suggest that Method and Result Comparison citations do not contribute equally to the directional alignment between the novelty measures and the external novelty benchmark. Increasing the weight assigned to Method tends to strengthen the positive association, whereas increasing the weight assigned to Result Comparison does not yield a comparable improvement and can weaken the positive association under Mean aggregation. These findings provide additional support for assigning a relatively higher weight to Method citations in the baseline specification and suggest that Method citations play a more influential role in the observed citation-intent–novelty relationship in our setting.

**Table 9. Alignment of novelty metrics with benchmark under expanded intent weight gradient**

| **Panel A  Method: Result: Background = 5:3:1** | | | | | | | | |
|---|---|---|---|---|---|---|---|---|
| | **CTD** | | | | **Mean** | | | |
| | (1) | (2) | (3) | (4) | (5) | (6) | (7) | (8) |
| ori | $0.011^{**}$ | | | | $-3.479^{***}$ | | | |
| | (0.004) | | | | (0.336) | | | |
| freq | | $0.013^{***}$ | | | | $-0.541^{***}$ | | |
| | | (0.003) | | | | (0.130) | | |
| intent | | | $0.020^{***}$ | | | | $0.198^{***}$ | |
| | | | (0.002) | | | | (0.052) | |
| both | | | | $0.011^{***}$ | | | | $0.100^{**}$ |
| | | | | (0.002) | | | | (0.025) |
| Pseudo $R^2$ | 0.059 | 0.060 | 0.076 | 0.072 | 0.077 | 0.061 | 0.060 | 0.061 |
| AUC | 0.666 | 0.667 | 0.687 | 0.686 | 0.691 | 0.669 | 0.666 | 0.667 |
| Obs. | 4,490 | 4,490 | 4,490 | 4,490 | 4,490 | 4,490 | 4,490 | 4,490 |
| **Panel B Method: Result: Background = 5:2:1** | | | | | | | | |
| | **CTD** | | | | **Mean** | | | |
| | (1) | (2) | (3) | (4) | (5) | (6) | (7) | (8) |
| ori | $0.011^{**}$ | | | | $-3.479^{***}$ | | | |
| | (0.004) | | | | (0.336) | | | |
| freq | | $0.013^{***}$ | | | | $-0.541^{***}$ | | |
| | | (0.003) | | | | (0.130) | | |
| intent | | | $0.023^{***}$ | | | | $0.267^{***}$ | |
| | | | (0.002) | | | | (0.054) | |
| both | | | | $0.012^{***}$ | | | | $0.128^{***}$ |
| | | | | (0.002) | | | | (0.026) |
| Pseudo $R^2$ | 0.059 | 0.060 | 0.079 | 0.074 | 0.077 | 0.061 | 0.062 | 0.062 |
| AUC | 0.666 | 0.667 | 0.691 | 0.690 | 0.691 | 0.669 | 0.669 | 0.669 |
| Obs. | 4,490 | 4,490 | 4,490 | 4,490 | 4,490 | 4,490 | 4,490 | 4,490 |
| **Panel C Method: Result: Background = 3:5:1** | | | | | | | | |
| | **CTD** | | | | **Mean** | | | |
| | (1) | (2) | (3) | (4) | (5) | (6) | (7) | (8) |
| ori | $0.011^{**}$ | | | | $-3.479^{***}$ | | | |
| | (0.004) | | | | (0.336) | | | |
| freq | | $0.013^{***}$ | | | | $-0.541^{***}$ | | |
| | | (0.003) | | | | (0.130) | | |
| intent | | | $0.016^{***}$ | | | | $-0.128^{*}$ | |
| | | | (0.003) | | | | (0.065) | |
| both | | | | $0.009^{***}$ | | | | -0.009 |
| | | | | (0.002) | | | | (0.029) |
| Pseudo $R^2$ | 0.059 | 0.060 | 0.066 | 0.065 | 0.077 | 0.061 | 0.058 | 0.058 |
| AUC | 0.666 | 0.667 | 0.674 | 0.674 | 0.691 | 0.669 | 0.668 | 0.666 |
| Obs. | 4,490 | 4,490 | 4,490 | 4,490 | 4,490 | 4,490 | 4,490 | 4,490 |

Note: $^{*}p<0.05$, $^{**}p<0.01$, $^{***}p<0.001$.

### 4.4.3 Sensitivity to Alternative Functional Forms

We conducted additional robustness analyses by modifying the functional forms specified in Equations (2) and (3).

First, we examined the functional form used to construct the importance weight of an individual knowledge unit. In Equation (2), citation frequency and citation intent are combined multiplicatively. We replaced this multiplicative specification with an additive formulation and recalculated the novelty measures and corresponding regression models. This analysis examines whether the limited additional contribution of citation frequency when combined with citation intent depends on the specific multiplicative formulation. Because this modification affects only the *both* specification, which incorporates both citation frequency and citation intent, **Table 10** reports the results for this specification only.

The results show that changing the combination of citation frequency and citation intent from a multiplicative to an additive form affects the results for the *both* specification. Under the CTD aggregation method, the AUC decreases from 0.685 under the original multiplicative specification in **Table 5** to 0.674 under the additive specification. Under the Mean aggregation method, the estimated coefficient is negative, although not statistically significant, whereas it is positive and statistically significant under the original multiplicative specification. These results suggest that the multiplicative formulation provides a more effective way of jointly incorporating citation frequency and citation intent than the additive formulation in our setting. However, the main comparison remains unchanged: the measure incorporating both citation frequency and citation intent does not show higher discriminative performance than the measure incorporating citation intent alone. The conclusion that citation frequency provides limited additional information beyond citation intent is therefore not affected by the alternative formulation of Equation (2).

Second, we examined two alternative formulations of Equation (3), which determines how the importance weights of two knowledge units are incorporated into their pairwise novelty. The first formulation uses the arithmetic mean of the two importance weights, so that the pairwise adjustment reflects their average importance. The second uses the direct product of the two importance weights, allowing the two weights to jointly determine the pairwise adjustment without taking the square root. The corresponding formulas are presented below:

$$Novelty_{i,j}^{w} = Novelty_{i,j}^{base} \cdot (w_i + w_j)/2 \tag{4}$$

$$Novelty_{i,j}^{w} = Novelty_{i,j}^{base} \cdot (w_i \cdot w_j) \tag{5}$$

The results are reported in **Table 11**. Under both the *arithmetic* and *product* formulations, the main patterns observed in **Table 5** remain broadly consistent. Under the CTD aggregation method, all novelty measures have positive and statistically significant coefficients, while measures incorporating citation intent have higher AUC values than their corresponding specifications without citation intent. Under the Mean aggregation method, the specification without citation intent remains negatively and statistically significantly associated with the dependent variable, whereas incorporating citation intent changes the coefficient to a positive and statistically significant value. These results indicate that the main relationship between citation intent weighting and the external novelty benchmark is broadly robust to alternative formulations for combining the importance weights of paired knowledge units.

**Table 10. Robustness Test Using an Additive Formulation of Citation Frequency and Citation Intent**

| | (1) | (2) |
|---|---|---|
| both-CTD | $0.010^{***}$ | |
| | (0.002) | |
| both-Mean | | -0.021 |
| | | (0.053) |
| | | |
| Pseudo R2 | 0.066 | 0.058 |
| AUC | 0.674 | 0.666 |
| Obs. | 4,490 | 4,490 |

Note: $^{*}p<0.05$, $^{**}p<0.01$, $^{***}p<0.001$.

**Table 11. Robustness Test Using Alternative Aggregation Forms of Knowledge-Unit Importance**

| **Panel A: arithmetic mean** | | | | | | | | |
|---|---|---|---|---|---|---|---|---|
| | **CTD** | | | | **Mean** | | | |
| | (1) | (2) | (3) | (4) | (5) | (6) | (7) | (8) |
| ori | $0.011^{**}$ | | | | $-3.479^{***}$ | | | |
| | (0.004) | | | | (0.336) | | | |
| freq | | $0.012^{***}$ | | | | $-0.462^{***}$ | | |
| | | (0.003) | | | | (0.120) | | |
| intent | | | $0.029^{***}$ | | | | $0.283^{**}$ | |
| | | | (0.003) | | | | (0.089) | |
| both | | | | $0.013^{***}$ | | | | $0.130^{***}$ |
| | | | | (0.002) | | | | (0.036) |
| Pseudo R2 | 0.059 | 0.060 | 0.078 | 0.075 | 0.077 | 0.060 | 0.059 | 0.060 |
| AUC | 0.666 | 0.668 | 0.689 | 0.691 | 0.691 | 0.669 | 0.666 | 0.667 |
| Obs. | 4,490 | 4,490 | 4,490 | 4,490 | 4,490 | 4,490 | 4,490 | 4,490 |
| **Panel B: direct product** | | | | | | | | |
| | **CTD** | | | | **Mean** | | | |
| | (1) | (2) | (3) | (4) | (5) | (6) | (7) | (8) |
| ori | $0.011^{**}$ | | | | $-3.479^{***}$ | | | |
| | (0.004) | | | | (0.336) | | | |
| freq | | $0.006^{**}$ | | | | -0.021 | | |
| | | (0.002) | | | | (0.040) | | |
| intent | | | $0.013^{***}$ | | | | $0.139^{***}$ | |
| | | | (0.001) | | | | (0.028) | |
| both | | | | $0.002^{**}$ | | | | $0.025^{***}$ |
| | | | | (0.001) | | | | (0.006) |
| Pseudo R2 | 0.059 | 0.060 | 0.076 | 0.065 | 0.077 | 0.058 | 0.062 | 0.061 |
| AUC | 0.666 | 0.667 | 0.688 | 0.678 | 0.691 | 0.666 | 0.669 | 0.669 |
| Obs. | 4,490 | 4,490 | 4,490 | 4,490 | 4,490 | 4,490 | 4,490 | 4,490 |

Note: $^{*}p<0.05$, $^{**}p<0.01$, $^{***}p<0.001$.

# 5. Discussion

## 5.1 Implications

With the increasing use of text-mining technologies in scientometrics, full-text analysis provides new opportunities to refine traditional research evaluation measures. Focusing on paper novelty, this study uses deep learning models to classify citation intents and incorporates these intents as weights to represent the relative importance of proxy knowledge units. The findings have implications for scientometrics and research evaluation in three areas:

First, at the theoretical level, this study highlights the heterogeneous roles of knowledge units within the recombinant innovation framework. Traditional citation-based novelty measures commonly rely on an equal-weight assumption, treating cited references as equally important to a focal paper's knowledge base. However, cited knowledge can serve different roles in the research process and may therefore contribute differently to knowledge recombination. By incorporating citation intent into the weighting of cited knowledge units, this study provides a way to represent such heterogeneity within combinatorial novelty measurement. The empirical results provide support for relaxing the equal-weight assumption and suggest that distinguishing the roles of knowledge units is relevant to the development of novelty measures.

Second, at the methodological level, this study provides a framework for operationalizing heterogeneous knowledge contributions in combinatorial novelty measurement. The empirical comparison shows that citation frequency alone provides limited evidence of improved alignment with external novelty assessments, whereas citation intent provides more informative differentiation of knowledge-unit importance. This finding suggests that the semantic context in which knowledge units are cited can provide information beyond their mention frequency. Furthermore, the sensitivity and robustness analyses show that the main empirical patterns are broadly maintained across alternative intent-weight specifications, pairwise novelty formulations, functional forms, and external novelty benchmarks. These results provide methodological insights for developing more differentiated and intent-aware scientometric indicators.

Finally, at the practical level, this study extends the application of citation intent classification beyond its use as a standalone NLP task. Previous research has focused largely on improving automated citation-intent classification, while its use in scientometric indicators remains relatively limited. Treating all citation relationships as homogeneous links may overlook differences in how cited knowledge contributes to a focal paper. By incorporating citation intent into novelty measurement, this study illustrates how citation-context information can be used to differentiate these relationships in a bibliometric indicator. Similar approaches could be explored in other citation-based measures, such as disruption indices, analyses of interdisciplinary knowledge flows, and assessments of substantive academic influence. These applications provide directions for extending citation-intent information to broader scientometric analyses.

## 5.2 Limitations and Future work

While this study incorporates citation intent into novelty measurement, several limitations provide directions for future research.

First, the tripartite classification of citation intent into Background, Method, and Result Comparison captures broad differences in how cited knowledge contributes to a paper, but it does not capture finer-grained differences in citation behavior. For example, background citations may range from routine references to theoretical foundations that play an important role in a study. Future research could therefore develop more fine-grained citation-intent classifications to distinguish these cases. In addition, the current framework assigns a single intent to each citation context. In practice, a citation may serve multiple purposes simultaneously (Lauscher et al., 2022). Future studies could build on recent methods for multi-intent citation classification (Ghosal et al., 2024; Quan et al., 2026) to identify and incorporate multiple intents within the same citation context.

Second, the empirical validation in this study focuses primarily on the biomedical domain and uses expert-evaluation datasets from F1000Prime and Nature Communications. Future research should examine whether the intent-aware framework generalizes to other disciplines, particularly fields in which research practices and citation behaviors differ from those in biomedical research. It would also be useful to examine whether the proposed measures can identify potentially disruptive or less widely recognized research in broader publication samples rather than primarily in expert-evaluated datasets.

Finally, this study uses the journals in which cited articles are published as proxies for knowledge units. Although this representation facilitates large-scale empirical analysis, journal-based knowledge units have limitations in conceptual precision (Fontana et al., 2020). In particular, citations to articles published in the same journal may refer to substantially different types of knowledge and may play different roles in the focal paper. This coarse-grained representation may therefore limit the precision of the resulting novelty measures. Future research could move beyond journal-level representations by extracting knowledge entities directly from the content of scientific papers using natural language processing methods. Citation intents associated with these entities could then be incorporated into novelty measurement to provide a more fine-grained representation of how knowledge is recombined within scientific papers.

# 6. Conclusion

Focusing on paper novelty measurement from the perspective of recombinant innovation, this study proposes a framework that relaxes the conventional equal-weight assumption by incorporating citation intent into combinatorial novelty measurement. By classifying citation contexts and assigning ordinal weights to different citation intents, the framework provides a feasible way to differentiate the roles of cited knowledge units within a paper. Validation against external novelty assessments shows that incorporating citation intent generally improves the directional alignment between measured novelty and external evaluations.

Furthmore, our comparative analyses show that citation frequency alone provides more limited evidence of improved alignment, whereas citation intent offers more informative differentiation of knowledge-unit importance. This finding highlights the value of moving beyond citation frequency toward the semantic context in which knowledge units are cited. Extensive sensitivity analyses further show that the main empirical patterns are broadly robust to alternative intent-weight specifications. Overall, this study demonstrates how citation-context information can be incorporated into large-scale novelty measurement and provides a methodological basis for further research on intent-aware scientometric indicators. It also illustrates a potential downstream application of automated citation-intent classification in scientometric analysis.

# Declarations

The authors declared no potential conflicts of interest with respect to the research, authorship, and publication of this article.

# Acknowledgments

This paper was supported by the Major Project of the National Social Science Fund of China (Grant No. 25&ZD298).